\documentclass[english]{astronomyletters}

\usepackage[hyperfootnotes=false]{hyperref}
\usepackage{babel}
\usepackage{csquotes}
\usepackage[backend=biber,
  style=numeric,
  citestyle=authoryear-comp,
  sorting=nyt,
  sortcites=false,
  maxcitenames=2,mincitenames=1,
  natbib=true,giveninits=true,
  uniquename=false,
  uniquelist=false,
  labeldateparts=true,
  maxbibnames=6,
  minbibnames=6,
  url=false,
  doi=false,
  isbn=false,
  eprint=false]{biblatex}
\usepackage{color}
\usepackage{amsmath}
\usepackage{amsfonts}
\usepackage{amssymb}
\usepackage{epsf}
\usepackage{graphicx}
\usepackage{gensymb}
\usepackage{float}
\usepackage{xspace}

\AtEveryBibitem{\ifentrytype{article}{\clearfield{title}}{}}
\DeclareDelimFormat{nameyeardelim}{\addspace}

\makeatletter
\newcommand{\cyrchar}{\@empty}
\makeatother

\newcommand{\code}[1]{\texttt{#1}}
\def\stella{\code{STEL\-LA}\xspace}

\newcommand{\WI}[2]{#1_{\mathrm{#2}}}

\begin{document}

\titles[Frequency Averaging of the Opacity]{
  Frequency Averaging of the Opacity of Expanding Supernova Envelopes
}

\authors[Potashov, Yudin]{
  \nextauth[marat.potashov@gmail.com]{M.~Sh.~Potashov}{1}
  \nextauth{A.~V.~Yudin}{2}
}

\affiliations{
  \nextaffil{Keldysh Institute of Applied Mathematics, Russian Academy of Sciences, Moscow, 125047 Russia}
  \nextaffil{National Research Center ``Kurchatov Institute,'' Moscow, 123182 Russia}
}

\def\received{Received September 2, 2026; revised September 14, 2026; accepted September 29, 2026}

\def\journame{AUTHOR'S ARXIV VERSION}

\wideabstract{
  We consider the frequency averaging of the radiative transfer equation in the comoving frame
  for freely and homologously expanding supernova envelopes.
  We show that the standard averaging over a frequency interval does not allow the Doppler term
  with the frequency derivative to be expressed via only the group quantities.
  We introduce an averaging operator over a logarithmic frequency scale for which
  the Doppler derivative is averaged exactly.
  We have derived the proper expression for the mean flux opacity that directly takes into account
  the continuum and the positions and strengths of lines of a specified atomic list
  in the Sobolev approximation in the diffusion limit.
}

\noindent\textit{This author-prepared version differs slightly from the article published in \emph{Astronomy Letters},
  Vol.~52, No.~10 (2026), pp.~530--541. The Version of Record is available at
  \href{https://doi.org/10.1134/S1063773726700593}{doi:10.1134/S1063773726700593}.}

\section{Introduction}

Radiative transfer is one of the main energy exchange mechanisms in a high-temperature plasma
and plays a decisive role in many astrophysical objects.
The interaction of matter with radiation is characterized by the opacity (or extinction) coefficient,
which has the meaning of the reciprocal photon mean free path.
Its frequency dependence reflects the ionic structure of matter.
In particular, bound--bound transitions form a dense ``forest'' of spectral lines
in the spectra of a multiply charged plasma that often makes a major contribution to the opacity.

The role of line opacity in supernova (SN) envelopes is particularly significant.
A rapid expansion of matter leads to a systematic Doppler change of the photon frequency
in the comoving frame.
Therefore, a propagating photon successively interacts with lines from various parts of the spectrum,
while its effective mean free path depends both on the line properties and on the velocity gradient.
A complete monochromatic line-by-line calculation retains the entire spectral information,
but its computational cost is extremely high at a huge number of atomic transitions.
Therefore, in real radiation-hydrodynamics calculations, there arises the need for passing
from a detailed spectrum to a reduced frequency description.
This reduction can be achieved by the choice of individual frequency grid points
or the averaging of detailed spectral information.
In both cases, the computational complexity is reduced, retaining the main effects
of the interaction of radiation with the continuum and spectral lines.

There is no Doppler coupling between frequencies in a stationary medium.
One of the methods of simplifying the problem in this case is opacity sampling (OS),
whereby the transfer equation is solved on a sparse frequency grid.
Another class of methods is based on an averaged representation of the spectrum
and combines its parts with similar opacities.
This includes the opacity distribution function (ODF) \citep{bookHubenyMihalas2014},
the \(k\)-distribution \citep{ChouArking1980,Stephens1984,WangShi1988},
and the Lebesgue averaging \citep{ShilkovGerthev2016}.
The ODF and the \(k\)-distribution are commonly used independently in separate spectral bands
and, in this sense, retain the multigroup organization of the calculation.
\citet{ShilkovGerthev2016} also gave a brief review of other spectral averaging methods.
All these methods reduce considerably the computational cost,
since they do not require a direct resolution of each spectral line.

In a nonuniformly moving medium, the averaging problem becomes more complicated,
since the Doppler transfer couples various parts of the spectrum.
The present-day versions of OS take into account this coupling by directed finite differences
on a common frequency grid \citep{HoffmannEtAl2014,PulsEtAl2020},
but a high accuracy still requires a large number of grid points.
For moving media, \citet{WehrseEtAl1998,WehrseEtAl2000a,WehrseEtAl2002} and \citet{BaschekEtAl2001}
proposed a generalized ODF, while \citet{ShilkovSivakov2018} proposed a generalized Lebesgue averaging.
The Doppler coupling of frequencies in them is included directly in the corresponding reduced
representation of the spectrum, allowing a significant computational gain compared to the direct
spectral calculation to be retained.

The multigroup approaches constitute a separate class.
The spectrum in them is divided into successive frequency groups for which the effective opacities
are constructed.
In the deterministic case where the real frequencies of a list of lines are used,
the monochromatic expansion opacity, which takes into account the successive interaction
of a photon with lines, serves as an initial quantity.
The first expression for it was proposed by \citet{KarpEtAl1977}.
However, the mean free path was calculated in the wrong direction along the characteristic;
this error was corrected by \citet{Blinnikov1996}.

There are also other multigroup methods.
A stochastic version was proposed by \citet{FriendCastor1983}.
Assuming that lines of various strengths form independent Poisson frequency distributions,
they obtained their form of the effective opacity for each frequency group.
\citet{EastmanPinto1993} independently derived a heuristic expression
that completely coincides with the Friend--Castor formula.

In this paper, we develop a deterministic version of this direction going back to the paper
of \citet{Blinnikov1996}.
Blinnikov's monochromatic expansion opacity serves as an initial quantity for the multigroup averaging.
The transfer equations are directly averaged within each group.
In this case, a complete list of lines is used: their positions and strengths initially enter into
the frequency-dependent expansion opacity \citep{Blinnikov1996,PotashovEtAl2021},
whereupon the group averaging is performed.
For this purpose, we construct a consistent frequency averaging operator of the transfer equation
and derive the corresponding mean flux opacity in the diffusion and Sobolev approximations
for homologous envelope expansion.

The paper is structured as follows.
Initially, we write the transfer equation in the comoving frame and the equations for its first
two angular moments.
Subsequently, we discuss the standard multigroup averaging and introduce a logarithmic operator
that allows the Doppler term with the frequency derivative to be averaged exactly.
Next, we derive the monochromatic expansion opacity, clarify its physical meaning,
and obtain the expression for the mean flux opacity from a specified list of lines
by two independent methods.
In the final section, we consider an approximate division of the frequency integrals
into interline intervals.

\section{The Radiative Transfer Equation}

Let us write the radiative transfer equation in the comoving frame for the spherically symmetric case
by discarding the terms of order \(\mathcal{O}\!\left((u/c)^2\right)\) as well as the advection
and aberration terms of the first order in \(u/c\) \citep{PotashovEtAl2021a}.
In addition, for simplicity, we will assume the conditions for free homologous expansion
to be fulfilled: \(u = r/t\), where \(r\) is the radius of the Lagrangian layer moving
with a radial velocity \(u\) and \(t\) is the time after the explosion.
According to the calculations of \citet{Utrobin2007}, the transition to this expansion
of the envelope of a typical type~II SN begins approximately from the third day after the explosion,
while in the SN~Ia models of \citet{Ropke2005} it begins within the first minutes.
The flow homology can break down if the SN ejecta interact with a dense circumstellar envelope.
The formulas derived below are not directly applicable to these regions.
\begin{align}\label{eq:didt:homol:approx}
  \frac{1}{c} \frac{\partial I_\nu}{\partial t}
  +& \mu\frac{\partial I_\nu}{\partial r}
  + \frac{\left(1-\mu^{2}\right)}{r} \frac{\partial I_\nu}{\partial \mu} -
  \nonumber\\
  - \frac{\nu}{c t}& \frac{\partial I_\nu}{\partial \nu}
  = \eta_\nu-\chi_\nu I_\nu\;.
\end{align}
Here, \(I_\nu = I_\nu(t, r, \mu)\) is the radiation intensity in the comoving frame,
\(\mu\) is the cosine of the angle between the radial direction and the light propagation direction,
\(\eta_\nu\) is the isotropic emissivity, and \(\chi_\nu\) is the isotropic opacity (extinction)
coefficient; the remaining notation is the standard one.

If we consider frequency ranges densely covered by lines
(for example, iron lines in the ultraviolet band),
then \(\eta_\nu\), \(\chi_\nu\), and, consequently, the intensity \(I_\nu\) itself
will be strongly oscillating functions of frequency.
The characteristic frequency width of the lines \(\Delta\nu\) is determined by their thermal broadening:
\[
  \frac{\Delta \nu}{\nu} = \frac{u_{\mathrm{th}}}{c},
\]
where \(u_{\mathrm{th}}\) is the thermal velocity.
Hence, the term containing the frequency derivative in Eq.~(\ref{eq:didt:homol:approx})
will relate to the other ones as \(u/u_{\mathrm{th}}\).
The condition \(u \gg u_{\mathrm{th}}\) is fulfilled in flows typical for SNe.
This explains the dominance of the Doppler term among the transport terms
of Eq.~(\ref{eq:didt:homol:approx}) and is an important condition for the applicability
of the Sobolev approximation \citep{bookSobolev1947,Castor1970,bookCastor2004}.

Taking the zeroth and first moments of Eq.~(\ref{eq:didt:homol:approx}),
we obtain the following equations \citep[see][]{bookMihalas1978}:
\begin{align}
  \label{eq:dj_operator}
  \mathcal{D}_J[J_\nu,H_\nu] &\equiv \frac{1}{c}\frac{\partial{J_\nu}}{\partial t}
  + \frac{1}{r^2}\frac{\partial}{\partial r}(r^2 H_\nu) - \nonumber\\
  &\quad - \frac{\nu}{ct}\frac{\partial J_\nu}{\partial\nu}
  = \eta_\nu-\chi_\nu J_\nu\;,\\
  \label{eq:dh_operator}
  \mathcal{D}_{H}[J_\nu,H_\nu,K_\nu] &\equiv \frac{1}{c}\frac{\partial {H_\nu}}{\partial t}
  + \frac{\partial K_\nu}{\partial r} + \nonumber\\
  &\mspace{-45mu} + \frac{3 K_\nu{-}J_\nu}{r}
  - \frac{\nu}{ct}\frac{\partial H_\nu}{\partial\nu}
  = -\chi_\nu H_\nu\;.
\end{align}
Here, \(\mathcal{D}_J\) and \(\mathcal{D}_H\) are the corresponding differential operators
and the quantities (Eddington moments) appearing in these equations are defined as
\begin{equation}\label{eq:moments}
  [J_\nu, H_\nu, K_\nu]\equiv\frac{1}{2} \int\limits_{-1}^{1} I_\nu(t, r, \mu)\left[1, \mu, \mu^{2}\right] \mathrm{d} \mu \;.
\end{equation}
The following physical quantities correspond to them:
the energy density, the flux, and the pressure tensor.

There are three unknowns in the system of two equations (\ref{eq:dj_operator}) and (\ref{eq:dh_operator}):
the Eddington moments \(J_\nu\), \(H_\nu\), and \(K_\nu\).
A variable Eddington factor \(\WI{f}{Edd}(r,\nu) = K_\nu/J_\nu\),
whose value is found from the solution of the steady-state transfer equation with scattering
once in several time steps \citep{thesisBlinnikov2000},
is introduced to eliminate the second moment \(K_\nu\) within the quasi-diffusion method
\citep{bookChetverushkin1985,bookCastor2004}.
In particular, this approach was selected in the \stella code
\citep{BlinnikovBartunov1993,BlinnikovEtAl1998,BlinnikovEtAl2000,BlinnikovEtAl2006,thesisBlinnikov2000}.

\section{Averaging the Transfer Equation}

Equations~(\ref{eq:dj_operator}) and (\ref{eq:dh_operator}) derived above are monochromatic.
Their complete (line-by-line) solution on a grid resolving all spectral lines
retains the entire frequency information, but requires an extremely large number of operations.
To apply these equations in radiation-hydrodynamics calculations,
it is necessary to pass to a finite number of frequency groups.
The Doppler terms \(\nu\,\partial J_\nu/\partial\nu\) and \(\nu\,\partial H_\nu/\partial\nu\),
which relate the moments at various frequencies, play a special role in this approach.
Below, we initially consider the standard averaging over a frequency interval
and subsequently the averaging over a logarithmic frequency scale
\citep[see also][]{PotashovEtAl2021a}.

\subsection*{The Standard Approach}

The standard method of averaging the transfer equation is as follows.
Let us introduce the averaging operator of some function \(F_\nu\) in a frequency interval
\(\mathrm{b} = (\nu_1,\nu_2)\) according to the definition
\begin{equation}\label{average_standard}
  \langle F \rangle_\mathrm{b} = \frac{1}{\triangle\nu_{12}}\!\int\limits_{\nu_1}^{\nu_2}\!\!
  F_{\tilde{\nu}} d\tilde{\nu},\quad
  \triangle\nu_{12}\equiv\nu_2-\nu_1,
\end{equation}
and pass from the monochromatic consideration of our system to the multigroup one.
For this purpose, we will integrate Eqs.~(\ref{eq:dj_operator}) and (\ref{eq:dh_operator})
over the frequency group \(\mathrm{b}\).
Our goal is to derive equations analogous to the initial ones (\ref{eq:dj_operator}) and (\ref{eq:dh_operator}),
but written for the frequency means.

The terms \(\partial F_\nu/\partial t\), \(\partial F_\nu/\partial r\), and \(F_\nu\)
will pass into \(\partial \langle F \rangle_\mathrm{b}/\partial t\),
\(\partial \langle F \rangle_\mathrm{b}/\partial r\), and \(\langle F\rangle_\mathrm{b}\), respectively
(here, by \(F_\nu\) we mean the required Eddington moments).

Unfortunately, the terms \(\nu\,\partial F_\nu/\partial\nu\) spoil the entire picture:
\begin{equation}\label{eq:nudnu}
  \begin{gathered}
    \left\langle \nu \frac{\partial F}{\partial \nu} \right\rangle_\mathrm{b}
    = \frac{1}{\triangle\nu_{12}}\!\int\limits_{\nu_1}^{\nu_2}\!\!\tilde{\nu}\frac{\partial F_{\tilde{\nu}}}{\partial\tilde{\nu}}d\tilde{\nu} = \\
    = \frac{\nu_1{+\nu_2}}{2}\frac{F_{\nu_2}{-}F_{\nu_1}}{\triangle\nu_{12}}+\frac{F_{\nu_1}{+}F_{\nu_2}}{2}-\langle F\rangle_\mathrm{b}.
  \end{gathered}
\end{equation}
For the frequency range where \(F_\nu\) deviates relatively little from its mean value,
the last two terms in (\ref{eq:nudnu}) almost cancel out.
This approximation holds in the \emph{visible} and \emph{infrared} spectral ranges,
where there are a relatively small number of lines.
Obviously, the first term on the right in (\ref{eq:nudnu}) then gives an approximation of the required mean.
However, as can be seen, the initial problem was not solved even under these conditions:
this expression depends on the values of the function itself at the edges of the interval
and not on its mean value over the interval.
In addition, in the \emph{ultraviolet} range, where there are a lot of metal lines in the spectrum,
the intensity changes by orders of magnitude, and the last two terms in Eq.~(\ref{eq:nudnu}) cannot be neglected.
In the next subsection, we point out the proper method of averaging the transfer equation
that allows us to cope with this problem.

\subsection*{The Proper Averaging Method}

Previously, \citet{PotashovYudin2022} proposed a different method of averaging the transfer equation~(\ref{eq:didt:homol:approx})
based on the operator
\begin{equation}\label{average_old}
  \langle F\rangle_\nu\equiv\int\limits_\nu^\infty \!\!F_{\tilde{\nu}}\frac{d\tilde{\nu}}{\tilde{\nu}}.
\end{equation}
Using this operator, the ``problem'' term with the frequency derivative in the left part
of the transfer equation was averaged exactly.
However, the method~(\ref{average_old}) cannot be recognized as a completely satisfactory one.
First, it includes the entire frequency range from a given \(\nu\) to infinity,
thereby making it difficult to extract and consider the narrow ranges of interest to us.
Second, the integral at low \(\nu\) (lower than the spectral peak) is virtually independent of \(\nu\).
Thus, we lose the information about the low-energy part of the spectrum.
Therefore, instead of (\ref{average_old}), we propose the following new method devoid of these shortcomings:
\begin{equation}\label{average_new}
  \{F\}_\nu\equiv\int\limits_{\nu\triangle^{-}}^{\nu\triangle^{+}}\!\!\!
  F_{\tilde{\nu}}\frac{d\tilde{\nu}}{\tilde{\nu}},
\end{equation}
where \(\triangle^{-}<\triangle^{+}\) are some fixed factors.
The index \(\nu\) near the braces in (\ref{average_new}) reminds us that this mean is a function
of the ``carrier'' frequency \(\nu\) and the averaging range \((\nu\triangle^{-},\nu\triangle^{+})\) moves with it.

A good resolution in all spectral regions can be ensured by choosing \(\triangle^{\pm}\).
In what follows, we will assume that \(0<\triangle^-\le 1<\triangle^+\),
so that the frequency \(\nu\) lies within the averaging interval or at its boundary.

The measure \(d\tilde{\nu}/\tilde{\nu}=d\ln\tilde{\nu}\) implies that the averaging is actually performed
over a logarithmic frequency scale, while the boundaries \(\nu\triangle^-\) and \(\nu\triangle^+\)
specify an interval of constant width on it.
An analogous logarithmic wavelength scale is used in the series of papers by
\citet{WehrseEtAl2000a,WehrseEtAl2000,WehrseEtAl2002,WehrseEtAl2003} and \citet{BaschekEtAl2001}.

Consider the averaging of the term with \(\partial/\partial\nu\) in Eqs.~(\ref{eq:dj_operator}) and (\ref{eq:dh_operator}):
\begin{gather}
  \Big\{\nu\frac{\partial F}{\partial\nu}\Big\}_\nu=\!\int\limits_{\nu\triangle^{-}}^{\nu\triangle^{+}}\!\!\!
  \tilde{\nu}\frac{\partial F_{\tilde{\nu}}}{\partial\tilde{\nu}}\frac{d\tilde{\nu}}{\tilde{\nu}}=F_{\nu\triangle^{+}}-F_{\nu\triangle^{-}},\\
  \begin{gathered}
    \nu\frac{\partial}{\partial\nu}\{F\}_\nu=\nu\frac{\partial}{\partial\nu}\!\!\int\limits_{\nu\triangle^{-}}^{\nu\triangle^{+}}\!\!\!
    F_{\tilde{\nu}}\frac{d\tilde{\nu}}{\tilde{\nu}} = \\
    = F_{\nu\triangle^{+}}-F_{\nu\triangle^{-}}.
  \end{gathered}
\end{gather}
As can be seen, the mean of the derivative is equal to the derivative of the corresponding mean.
Hence, the system of monochromatic equations~(\ref{eq:dj_operator}) and (\ref{eq:dh_operator})
after the application of the operator~(\ref{average_new}) to them passes into
\begin{align}
  \label{eq:dj_operator_av}
  \mathcal{D}_J[\{J\}_\nu,\{H\}_\nu]&= \{\eta\}_\nu-\{\chi J\}_\nu\;,\\
  \label{eq:dh_operator_av}
  \mathcal{D}_{H}[\{J\}_\nu,\{H\}_\nu,\{K\}_\nu]&=-\{\chi H\}_\nu\;.
\end{align}
The differential operators \(\mathcal{D}\) here have exactly the same form as before,
but they act on the mean values of the Eddington moments.
However, it should be noted that the means of the \emph{product} of the Eddington moments
by the opacity \(\chi_\nu\) are still present in the right parts of system~(\ref{eq:dj_operator_av}) and (\ref{eq:dh_operator_av}).
In the next subsection, we point out the methods of transforming the right parts into functions of \(\{J\}_\nu\) and \(\{H\}_\nu\).

\subsection*{The Right Part of the Transfer Equation}

In order that the system of equations~(\ref{eq:dj_operator_av}) and (\ref{eq:dh_operator_av}) become closed,
it is necessary to transform its right parts into functions of \(\{J\}_\nu\) and \(\{H\}_\nu\).
If we introduce the following definitions for the mean opacities \citep{PotashovEtAl2021a,Blinnikov1996}:
\begin{equation}\label{eq:mean_coeff}
  \chi^{J}_\nu \equiv \frac{\{ \chi J \}_\nu}{\{ J\}_\nu},
  \quad
  \chi^H_\nu \equiv \frac{\{ \chi H \}_\nu}{\{ H\}_\nu},
\end{equation}
then the right parts of Eqs.~(\ref{eq:dj_operator_av}) and (\ref{eq:dh_operator_av}) will appear as
\(\{\eta\}_\nu - \chi^{J}_\nu \{J\}_\nu\) and \(-\chi^H_\nu \{H\}_\nu\), respectively.
Here, \(\chi^{J}_\nu\) is the direct mean and \(\chi^H_\nu\) is the flux mean.

The mean opacities~(\ref{eq:mean_coeff}) introduced above contain the monochromatic mean intensity and flux.
Since they are unknown, they should be replaced by their approximate values \(J^\ast_\nu\) and \(H^\ast_\nu\).
We will use the expressions following from the diffusion approximation considered, for example,
in \citet{Blinnikov1996,thesisBlinnikov2000}.
It is a special case of the quasi-homogeneous approximation characteristic of optically thick subphotospheric layers.
In the ultraviolet frequency range, this approximation will hold in the entire range:
\begin{equation}\label{eq:expansion_opacity:JH}
  \begin{aligned}
    J^\ast_\nu(t, r) &\approx B_\nu(t, r), \\
    H^\ast_\nu(t, r) &\approx
    -\frac{1}{3 \WI{\chi}{SB}}
    \frac{\partial B_\nu}{\partial T}\frac{\partial T}{\partial r},
  \end{aligned}
\end{equation}
where \(B_\nu(t,r)\) is the local equilibrium Planck function and \(\WI{\chi}{SB}=\WI{\chi}{SB}(t,r,\nu)\)
is the monochromatic expansion opacity in the diffusion limit (see Eq.~(\ref{chi_SB}) below).
Substituting (\ref{eq:expansion_opacity:JH}) into (\ref{eq:mean_coeff}) gives the final mean opacities.

Let us first consider the direct mean \(\chi^J_\nu\).
For its simplification, we will assume the averaging band to be narrow enough
for the Planck function to change slowly within it.
We can then set \(J^\ast_{\tilde\nu}\simeq B_{\tilde\nu}\simeq B_\nu\) in the definition~(\ref{eq:mean_coeff})
and for the direct mean immediately obtain
\begin{equation}\label{eq:chi:J:direct:simple}
  \begin{gathered}
    \chi^J_\nu
    \simeq
    \frac{1}{\ln(\triangle^+/\triangle^-)}
    \int\limits_{\nu\triangle^-}^{\nu\triangle^+}
    \chi_{\tilde\nu}\frac{d\tilde\nu}{\tilde\nu} = \\
    =\frac{\{\chi\}_\nu}{\ln(\triangle^+/\triangle^-)}
    \simeq
    \frac{1}{\nu(\triangle^+{-}\triangle^-)}
    \int\limits_{\nu\triangle^-}^{\nu\triangle^+}
    \chi_{\tilde\nu}\,d\tilde\nu.
  \end{gathered}
\end{equation}
In the last transition, we additionally used \(\tilde\nu\simeq\nu\) within the narrow band.
Beyond the scope of the simple Sobolev approximation and when allowing the transfer within a finite line profile,
it is necessary to determine \(J^\ast_\nu\) within the profile,
making it much more difficult to calculate the direct mean;
this problem was investigated, in particular, in the thesis of \citet{thesisSorokina2004}.
However, in the adopted approximation, Eq.~(\ref{eq:chi:J:direct:simple}) for the direct mean
has the trivial form of a standard frequency mean.
Therefore, below we will focus on the calculation of the flux mean \(\chi^H_\nu\).

\section{The Mean Opacity for the Flux Equation}

\begin{figure*}[!t]
  \centering
  \includegraphics[width=0.9\textwidth]{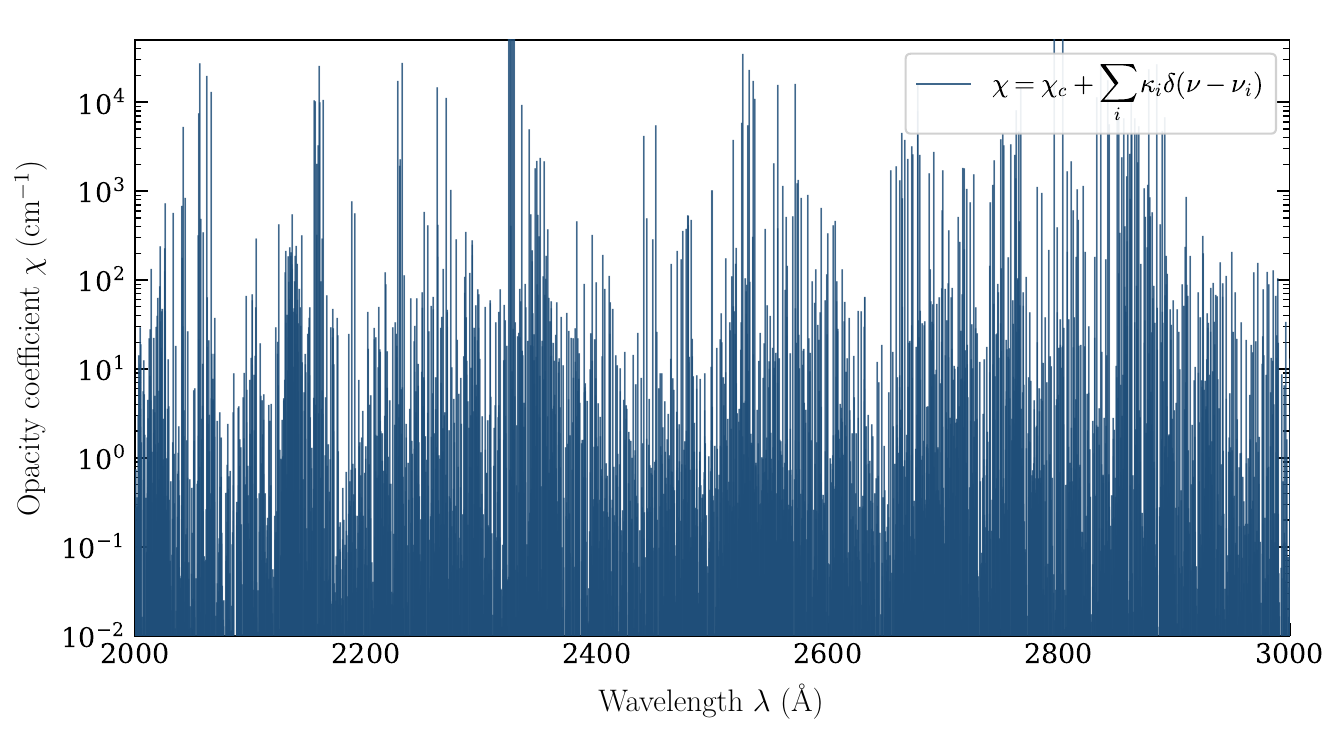}
  \caption{Total opacity~(\ref{eq:chi}) in the comoving frame for the illustrative calculation described in the text.
    The spectral lines of the deterministic list form a characteristic ``comb'' of absorption peaks
    with various strengths above the background continuum level \(\WI{\chi}{c} \approx 2\times 10^{-15}\text{ cm}^{-1}\).
  }
  \label{fig:chi}
\end{figure*}

In this section, we will follow the notation adopted in \citet{Blinnikov1996}.
Let us write the opacity as
\begin{equation}\label{eq:chi}
  \chi(t,r,\nu) = \WI{\chi}{c}(t,r,\nu) + \sum_i \kappa_i(t,r)\delta(\nu{-}\nu_i),
\end{equation}
where \(\WI{\chi}{c}\) is the continuum opacity,
\(\kappa_i(t,r)\) is the frequency-integrated strength of line \(i\),
and \(\delta\) is Dirac's delta function.
An illustrative form of the opacity~(\ref{eq:chi}) is shown in Fig.~\ref{fig:chi}.
The line frequencies, oscillator strengths, and level energies were taken from the lists of \citet{Kurucz2018}.
To illustrate the conditions in the envelope of a typical type~IIP SN without tying to the model of a specific SN,
we took a solar chemical composition, a temperature \(T=10^4\text{ K}\),
a density \(\rho=10^{-13}\text{ g cm}^{-3}\), and a time after the explosion \(t=10\text{ days}\).
The ionization and the level populations were calculated in the Saha--Boltzmann approximation.

Let us introduce a dimensionless function \(\mathcal{P}\):
\begin{equation}\label{eq:P_function}
  \begin{gathered}
    \mathcal{P}(t, r, \nu_1, \nu_2) \equiv \\
    \equiv \exp\Big[{-}ct\nu_1\!\!\int\limits_{\nu_1}^{\nu_2}\!
      \chi(t\nu_1/\bar\nu, r, \bar\nu)
    \frac{\mathrm{d}\bar\nu}{\bar\nu^2} \Big],
  \end{gathered}
\end{equation}
whose physical meaning is discussed below.
Using this function, we can write the expression for the monochromatic opacity
first derived by \citet{Blinnikov1996}:
\begin{equation}\label{chi_SB}
  \WI{\chi}{SB}^{-1}(t,r,\nu)=ct\nu\!\!\int\limits_\nu^\infty\!\mathcal{P}(t,r,\nu,\bar\nu)\frac{\mathrm{d}\bar\nu}{\bar\nu^2}.
\end{equation}
When considering the diffusion limit, according to (\ref{eq:mean_coeff}) and (\ref{eq:expansion_opacity:JH}),
for the mean flux opacity in the range \((\nu_1\div\nu_2)\) it is now easy to obtain
\begin{equation}\label{eq:chi:H:final}
  \chi^H_\nu\equiv\frac{\mathcal{N}}{\mathcal{D}},
\end{equation}
where the expressions for the numerator \(\mathcal{N}\) and the denominator \(\mathcal{D}\) are
\begin{align}
  \label{chi_average_N}
  \mathcal{N}&=\int\limits_{\nu_1}^{\nu_2}\chi(\nu){\WI{\chi}{SB}^{-1}(\nu)}R(\nu)\frac{\mathrm{d}\nu}{\nu},\\
  \label{chi_average_D}
  \mathcal{D}&=\int\limits_{\nu_1}^{\nu_2}\WI{\chi^{-1}}{SB}(\nu)R(\nu)\frac{\mathrm{d}\nu}{\nu},
\end{align}
while the factor \(\mathrm{d}\nu/\nu\) emerges due to the adopted averaging law~(\ref{average_new}).
The factor \(R(\nu)\), as in the case of the Rosseland mean, arises from the term \(\partial B_\nu/\partial T\)
in (\ref{eq:expansion_opacity:JH}).
It is
\begin{equation}
  \begin{gathered}
    R(\nu) = \frac{\nu^4 }{\big(e^{\frac{h\nu}{kT}}-1\big)^2}e^{\frac{h\nu}{kT}} =\\
    = \frac{\nu^4}{2\left(\cosh{\frac{h\nu}{kT}}{-}1\right)}
    = \frac{\nu^4}{4\sinh^2{\!\frac{h\nu}{2kT}}}.
  \end{gathered}
\end{equation}

\subsection*{The Physical Meaning of the Function \(\mathcal{P}\) and the Quantity \(\WI{\chi}{SB}\)}

For homologous expansion, the motion of a photon along the characteristic
can be conveniently described not only by the frequency variable, but also by the geometrical length.
If the photon at time \(t\) has a frequency \(\nu_1\), then earlier it had a frequency \(\bar\nu>\nu_1\)
at time \(t'=t\nu_1/\bar\nu\) on the same characteristic.
Therefore, the length element along the characteristic is
\begin{equation}\label{eq:char:length:freq}
  d\ell=c\,|dt'|=ct\nu_1\frac{d\bar\nu}{\bar\nu^2}.
\end{equation}
In a small segment \(\Delta\ell_j\), the probability to traverse it without any interaction is \(1-\chi_j\Delta\ell_j\).
For a sequence of small segments, the probability of photon survival on a length \(\ell=\sum_j\Delta\ell_j\) is
\begin{equation}\label{eq:survival:product}
  \begin{gathered}
    P_{\rm surv}(\ell)
    =\prod_j(1-\chi_j\Delta\ell_j) \\
    \to
    \exp\Big[{-}\!\!\int\! \chi\,d\ell\Big].
  \end{gathered}
\end{equation}
Here, the integral in the exponential is the optical depth along the characteristic \(\tau\).
Substituting (\ref{eq:char:length:freq}) and integrating between the frequencies \(\nu_2\) and \(\nu_1\), we obtain
\begin{equation}\label{eq:tau:char:freq}
  \tau(t,r,\nu_1,\nu_2)
  =ct\nu_1\!\!\int\limits_{\nu_1}^{\nu_2}\!
  \chi(t\nu_1/\bar\nu,r,\bar\nu)\frac{d\bar\nu}{\bar\nu^2}.
\end{equation}
Consequently, the function \(\mathcal{P}\) introduced in (\ref{eq:P_function}) is simply
\begin{equation}\label{eq:P:survival:tau}
  \mathcal{P}(t,r,\nu_1,\nu_2)=\exp\big[{-}\tau(t,r,\nu_1,\nu_2)\big],
\end{equation}
i.e., the probability to traverse the segment along the characteristic from the higher frequency \(\nu_2\)
to the frequency \(\nu_1\) without absorption or scattering.

Let us now find the mean geometrical path that the photon traverses along this characteristic.
The probability for the photon to reach a distance \(\ell\) without any interaction is \(\WI{P}{surv}(\ell)\)
and a distance \(\ell+d\ell\), naturally, is \(\WI{P}{surv}(\ell+d\ell)\).
Hence,
\begin{equation}
  \WI{P}{surv}(\ell)-\WI{P}{surv}(\ell+d\ell)=-\frac{d\WI{P}{surv}(\ell)}{d\ell}d\ell
\end{equation}
gives the probability for the photon to be absorbed or scattered precisely in the interval \((\ell\div\ell+d\ell)\).
The mean free path is then
\begin{equation}\label{eq:mean:path:survival}
  \langle \ell\rangle=
  {-}\!\int\limits_0^{ct}\!\ell\frac{d\WI{P}{surv}(\ell)}{d\ell}d\ell
  =\int\limits_0^{ct}\!\mathcal{P}(\ell)\,d\ell,
\end{equation}
where we took the integral by parts and assumed that \(\WI{P}{surv}(ct)=0\).
It remains to note that the right part of Eq.~(\ref{chi_SB}) after the substitution of \(\ell\)
for the variable of integration using (\ref{eq:char:length:freq}) has exactly the same form:
\begin{equation}\label{eq:chiSB:survival:length}
  \WI{\chi}{SB}^{-1}(t,r,\nu)
  =\int\limits_0^{ct}\mathcal{P}(\ell)\,d\ell
  =\langle \ell\rangle .
\end{equation}
In the adopted Sobolev limit, \(\WI{\chi}{SB}\) corresponds to the monochromatic effective opacities
introduced for a deterministic moving medium in
\citet{WehrseEtAl2000a,WehrseEtAl2000,WehrseEtAl2003}.
The logarithmic wavelength scale \(\xi=\ln\lambda=-\ln\nu+\mathrm{const}\) is used in them,
while the reciprocal effective opacity is also defined by the integral of the traversal function
along the characteristic.

Thus, \(\WI{\chi}{SB}^{-1}\) has a simple geometrical meaning:
this is the photon mean free path along the characteristic until the first interaction with matter
(absorption or scattering).

\subsection*{Transformation of the Expression for \(\chi^{H}_\nu\)}

In the numerator \(\mathcal{N}\) (\ref{chi_average_N}), the expression for the mean opacity \(\chi^{H}_\nu\)
derived above includes the integral of the local opacity \(\chi(\nu)\), while the latter, according to (\ref{eq:chi}),
contains the contribution of lines that is the sum of delta functions (see also Fig.~\ref{fig:chi}).
It turns out that the expression for \(\mathcal{N}\) can be regularized by getting rid of the delta functions
and by writing it only via \(\WI{\chi}{SB}\) and its derivatives with respect to \(\nu\) and \(t\).

Let us return to Eq.~(\ref{eq:P_function}) for \(\mathcal{P}(t,r,\nu_1,\nu_2)\) and differentiate it
initially with respect to \(\nu_1\) (we omit the arguments of the function \(\mathcal{P}\) for short):
\begin{align}
  \nu_1\frac{\partial \mathcal{P}}{\partial\nu_1} = ct&\mathcal{P}\bigg\{\chi(t,r,\nu_1)-\nu_1\!\!\int\limits_{\nu_1}^{\nu_2}\!
    \Big[\chi(t\nu_1/\bar\nu, r, \bar\nu) + \nonumber\\
    &+\frac{\nu_1 t}{\bar\nu}\frac{\partial\chi(t\nu_1/\bar\nu,r,\bar\nu)}{\partial t}\Big]
  \frac{\mathrm{d}\bar\nu}{\bar\nu^2} \bigg\},
\end{align}
and subsequently with respect to \(t\):
\begin{align}
  t\frac{\partial \mathcal{P}}{\partial t} = -ct&\mathcal{P}\nu_1\!\!\int\limits_{\nu_1}^{\nu_2}\!
  \Big[\chi(t\nu_1/\bar\nu, r, \bar\nu) + \nonumber\\
  &+\frac{\nu_1 t}{\bar\nu}\frac{\partial\chi(t\nu_1/\bar\nu,r,\bar\nu)}{\partial t}\Big]
  \frac{\mathrm{d}\bar\nu}{\bar\nu^2}.
\end{align}
Thus,
\begin{equation}\label{chiE}
  \begin{gathered}
    \nu_1\frac{\partial \mathcal{P}}{\partial\nu_1}-t\frac{\partial \mathcal{P}}{\partial t}
    = \frac{\partial \nu_1\mathcal{P}}{\partial\nu_1} - \\
    -\frac{\partial t\mathcal{P}}{\partial t}
    = ct\chi(t,r,\nu_1)\mathcal{P}(t,r,\nu_1,\nu_2).
  \end{gathered}
\end{equation}
Let us now write the numerator of Eq.~(\ref{chi_average_N}) for \(\chi_\nu^H\) using (\ref{chi_SB}) as
\begin{equation}
  \begin{aligned}
    \mathcal{N} &= \int\limits_{\nu_1}^{\nu_2}\!\chi(\nu)\WI{\chi}{SB}^{-1}(\nu)R(\nu)\frac{\mathrm{d}\nu}{\nu} = \\
    &= ct\!\!\int\limits_{\nu_1}^{\nu_2}\!\!R(\nu)\mathrm{d}\nu\!\int\limits_\nu^\infty \!\!\chi(\nu)\mathcal{P}(t,r,\nu,\bar\nu)\frac{\mathrm{d}\bar\nu}{\bar\nu^2}.
  \end{aligned}
\end{equation}
As can be seen, the product \(\chi\mathcal{P}\), which, according to (\ref{chiE}),
can be expressed via the derivatives of \(\mathcal{P}\) with respect to \(\nu\) and \(t\)
(the left part of the equation), emerged in the second integral.
On the other hand, it is easy to see from Eq.~(\ref{chi_SB}) for \(\WI{\chi}{SB}\) that
\begin{align}
  \frac{\partial\WI{\chi}{SB}^{-1}}{\partial t}&=c\nu\!\!\int\limits_\nu^\infty\!
  \frac{\partial}{\partial t}\big(t\mathcal{P}(t,r,\nu,\bar\nu)\big)\frac{\mathrm{d}\bar\nu}{\bar\nu^2},\\
  \frac{\partial\WI{\chi}{SB}^{-1}}{\partial \nu}&=ct\!\!\int\limits_\nu^\infty\!
  \frac{\partial}{\partial\nu}\big(\nu \mathcal{P}(t,r,\nu,\bar\nu)\big)\frac{\mathrm{d}\bar\nu}{\bar\nu^2}-\frac{ct}{\nu}.
\end{align}
This means that the numerator~(\ref{chi_average_N}) of the expression for \(\chi^{H}_\nu\)
can be equivalently presented in the form
\begin{equation}\label{Numerator}
  \mathcal{N}=\int\limits_{\nu_1}^{\nu_2}R(\nu)\Big[1+\frac{\nu}{ct}\frac{\partial\WI{\chi}{SB}^{-1}}{\partial\nu}-\frac{1}{c}\frac{\partial\WI{\chi}{SB}^{-1}}{\partial t}\Big]\frac{\mathrm{d}\nu}{\nu}.
\end{equation}

\subsection*{The Expression for \(\WI{\chi}{SB}\) and the Numerator \(\mathcal{N}\)}

In this section, we will repeat the derivation of \citet{Blinnikov1996} for \(\WI{\chi}{SB}\)
with slight modifications based on Eq.~(\ref{eq:chi}).
Let us number all lines in order of increasing frequency.
We will assume that the separations between lines \(\triangle\nu\) are very small,
\(\triangle\nu\ll\nu\), and, hence, we can assume that the continuum opacity between lines
is approximately constant, although it can differ for different intervals.
Let us denote \(\WI{\chi}{c}\) in the range \((\nu_{k-1}\div\nu_k)\) by \(\chi_k\).
We will obtain first the expression for \(\mathcal{P}(\nu_1,\nu_2)\)
(the remaining variables, except for the frequency ones, will be omitted for short).
Let the nearest line with a frequency exceeding \(\nu_1\) have an index \(l\)
and the nearest one with a frequency lower than \(\nu_2\) have an index \(m\).
Then, according to (\ref{eq:P_function}), we have
\begin{gather}
  \begin{gathered}
    \ln \mathcal{P}(\nu_1,\nu_2) = -\nu_1 \Big\{s_l\Big(\frac{1}{\nu_1}{-}\frac{1}{\nu_l}\Big)+P_{l+1}^{m} + \\
    +s_{m+1}\Big(\frac{1}{\nu_m}{-}\frac{1}{\nu_2}\Big)+Q_{l}^{m}\Big\},\quad m\ge l,
  \end{gathered}\\
  \ln \mathcal{P}(\nu_1,\nu_2) = -s_l\Big(1{-}\frac{\nu_1}{\nu_2}\Big),\quad m=l{-}1,
\end{gather}
where we introduced the notation
\begin{equation}\label{eq:sk}
  s_k \equiv ct\chi_k
\end{equation}
and
\begin{align}
  \label{Pkn}
  P_k^n &\equiv\sum\limits_{i=k}^n s_i\Big(\frac{1}{\nu_{i-1}}-\frac{1}{\nu_i}\Big),\\
  \label{Qkn}
  Q_k^n &\equiv ct\sum\limits_{i=k}^n\frac{\kappa_i}{\nu_i^2}.
\end{align}
It is implied that the sums~(\ref{Pkn}) and (\ref{Qkn}) are zero for \(n<k\).
For the opacity \(\WI{\chi}{SB}\) from (\ref{chi_SB}) we then obtain
\begin{equation}\label{chi_SB_sum}
  \begin{aligned}
    \frac{1}{ct\WI{\chi}{SB}(\nu)} &= \frac{1{-}e^{s_l(\frac{\nu}{\nu_l}{-}1)}}{s_l} + \\
    &\mspace{-55mu}+ e^{s_l(\frac{\nu}{\nu_{l{-}1}}{-}1)}\sum\limits_{m=l}^\infty\frac{1{-}e^{s_{m+1}(\frac{\nu}{\nu_{m+1}}{-}\frac{\nu}{\nu_m})}}{s_{m+1}}\times \\
    &\mspace{-35mu}\times\exp\Big[{-}\nu (P_{l}^m{+}Q_l^m)\Big].
  \end{aligned}
\end{equation}
Here, as before, \(l\) is the index of the line nearest to \(\nu\), such that \(\nu_l\ge \nu\).

\begin{figure*}[!t]
  \centering
  \includegraphics[width=0.9\textwidth]{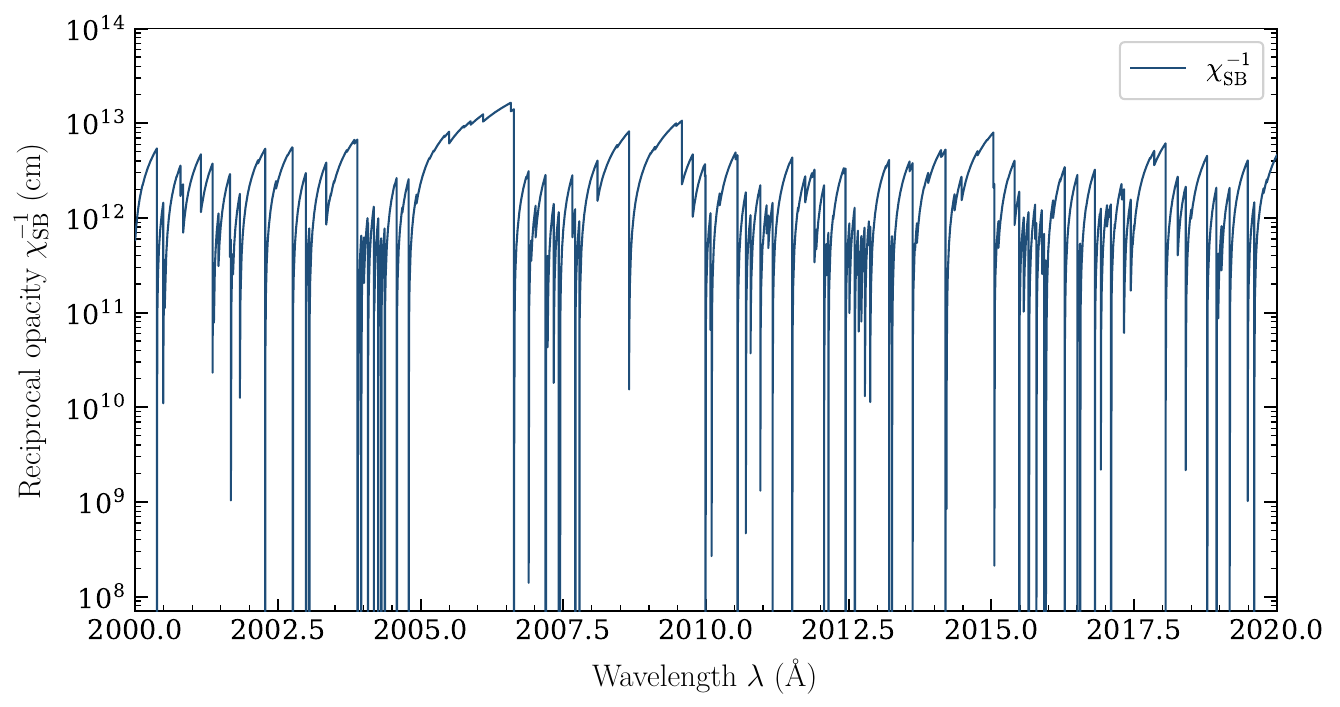}
  \caption{Reciprocal monochromatic opacity \(\WI{\chi}{SB}^{-1}\)
    calculated from the exact analytical formula~(\ref{chi_SB_sum}) for the same set of spectral lines as that in Fig.~\ref{fig:chi}.
    A characteristic saw-tooth structure with jumps at the line frequencies \(\nu_l\) can be seen.}
  \label{fig:chi_sb_inv}
\end{figure*}

The behavior of \(\WI{\chi}{SB}^{-1}\) for our illustrative set of lines from Fig.~\ref{fig:chi} is shown in Fig.~\ref{fig:chi_sb_inv};
for this example, the mean value of the parameter~(\ref{eq:sk}) is \(s\approx50\).
The teeth of the saw-tooth structure narrow down with increasing \(s\) and the effect of the expansion opacity
relative to the continuum becomes less distinct \citep{conferencePaperBlinnikov1997,thesisBlinnikov2000}.

To find the mean, we need to derive the expression for the numerator \(\mathcal{N}\) in the form~(\ref{Numerator})
by taking into account the peculiarities of the specific expression~(\ref{chi_SB_sum}) for \(\WI{\chi}{SB}\).
Let us first consider the frequency range \emph{between} lines.
An important property of the combination of the derivatives with respect to \(\nu\) and \(t\) in (\ref{Numerator})
is that it gives zero for an arbitrary function of the product \(\nu t\).
Given that \(s\) as well as \(P\) and \(Q\) are proportional to \(t\), the only expressions in (\ref{chi_SB_sum})
that do not depend on the product \(\nu t\) are the factors \(e^{-s_l}\) in the first term
(in \(e^{s_l(\frac{\nu}{\nu_l}{-}1)}\)) and in the factor \(e^{s_l(\frac{\nu}{\nu_{l{-}1}}{-}1)}\) at the sum in (\ref{chi_SB_sum}).
This gives
\begin{equation}\label{between_lines}
  \frac{\nu}{ct}\frac{\partial\WI{\chi}{SB}^{-1}}{\partial\nu}-\frac{1}{c}\frac{\partial\WI{\chi}{SB}^{-1}}{\partial t}=\frac{s_l}{ct\WI{\chi}{SB}}-1.
\end{equation}

Let us now consider the frequency range in the vicinity of a line.
An important property of Eq.~(\ref{chi_SB_sum}), which we should take into account during the differentiation,
is its discontinuity at the line frequencies (see also Fig.~\ref{fig:chi_sb_inv}).
Indeed, considering the bilateral limits, we obtain
\begin{equation}\label{eq:chi_SB:right}
  \WI{\chi}{SB}(\nu_l^{+})=
  \WI{\chi}{SB}(\nu_l^{-})e^{{-}\tau_l},
\end{equation}
where we introduced the notation for the Sobolev optical depth
\begin{equation}\label{tau}
  \tau_l\equiv\frac{ct\kappa_l}{\nu_l},
\end{equation}
and
\begin{equation}\label{eq:chi_SB:right_left}
  \WI{\chi}{SB}(\nu_l^{\pm})\equiv  \WI{\chi}{SB}(\nu{\rightarrow}\nu_l\pm 0).
\end{equation}
In an infinitely narrow vicinity of line \(l\), we can describe the behavior of the opacity
using the Heaviside step function \(\theta(\nu)\):
\begin{equation}
  \begin{gathered}
    \WI{\chi}{SB}^{-1}(\nu) = \WI{\chi}{SB}^{-1}(\nu_l^{-}) + \\
    +\big[\WI{\chi}{SB}^{-1}(\nu_l^{+})-\WI{\chi}{SB}^{-1}(\nu_l^{-})\big]\theta(\nu-\nu_l).
  \end{gathered}
\end{equation}
Substituting this expression into (\ref{Numerator}), when differentiating \(\theta(\nu-\nu_l)\) with respect to \(\nu\),
we obtain Dirac's delta function \(\delta(\nu-\nu_l)\).
Therefore, each line in Eq.~(\ref{Numerator}) after integration gives a contribution of the form
\begin{equation}\label{vklad}
  \frac{R(\nu_l)}{ct\WI{\chi}{SB}(\nu_l^{+})}\big(1-e^{{-}\tau_l}\big),
\end{equation}
where the term characteristic of the approximation of \citet{EastmanPinto1993} emerges in parentheses.

Gathering now the contributions from the integrals between the lines~(\ref{between_lines})
and from the lines~(\ref{vklad}), we obtain the following expression for the numerator \(\mathcal{N}\):
\begin{equation}\label{chi_average_2}
  \begin{gathered}
    ct\mathcal{N}=\int\limits_{\nu_1}^{\nu_2}\frac{s(\nu)R(\nu)}{\WI{\chi}{SB}(\nu)}\frac{\mathrm{d}\nu}{\nu} + \\
    +\sum\limits_{l=L}^{M}
    \frac{R(\nu_l)}{\WI{\chi}{SB}(\nu_l^{+})}\big(1{-}e^{{-}\tau_l}\big).
  \end{gathered}
\end{equation}
Here, the integral in the right part describes the continuum, while the sum gives the discrete contribution of the lines.
The summation is over all of the lines that fell into the range \((\nu_1\div\nu_2)\).

To conclude this section, note that we can write the following compact expression for \(\WI{\chi}{SB}(\nu_l^{+})\)
appearing in (\ref{vklad}) and (\ref{chi_average_2}):
\begin{equation}\label{chi_SB_plus}
  \begin{gathered}
    \frac{1}{ct\WI{\chi}{SB}(\nu_l^{+})} = \sum\limits_{m=l}^\infty\frac{1{-}e^{s_{m+1}(\frac{\nu_l}{\nu_{m+1}}{-}\frac{\nu_l}{\nu_m})}}{s_{m+1}}\times \\
    \times\exp\Big[{-}\nu_l (P_{l{+}1}^m{+}Q_{l{+}1}^m)\Big].
  \end{gathered}
\end{equation}
Recall that \(P_n^k\) and \(Q_n^k\) are zero for \(k<n\).

\section{An Alternative Derivation of Eq.~(49) for
\texorpdfstring{\(\mathcal{N}\)}{N}}

Since Eq.~(\ref{chi_average_2}) for the numerator \(\mathcal{N}\) derived above is extremely important,
we present its alternative derivation in this section.
When calculating \(\chi^{H}_\nu=\mathcal{N}/\mathcal{D}\),
we have to integrate the product of the \(\delta\)-function by the discontinuous (at the same point!)
function \(\WI{\chi}{SB}^{-1}\) in the numerator.
This procedure requires particular caution.
Below, we present an alternative method of derivation, box regularization,
an approximation of the \(\delta\)-function by a narrow rectangular profile followed by the passage to the limit.

Let us calculate the contribution from one line \(\nu_l\) with a strength \(\kappa_l\).
In this case, instead of the delta function \(\delta(\nu-\nu_l)\), as in (\ref{eq:chi}),
we will choose a symmetric rectangular profile of width \(2\varepsilon\) to approximate the line profile:
\[
  \begin{gathered}
    \chi_{l,\varepsilon}(\nu) = \kappa_l \, \phi_\varepsilon(\nu-\nu_l), \\
    \phi_\varepsilon(x) =
    \begin{cases}
      \frac{1}{2\varepsilon}, & |x|\le\varepsilon,\\
      0, & |x|>\varepsilon.
    \end{cases}
  \end{gathered}
\]
When \(\varepsilon \rightarrow 0\), we have \(\phi_\varepsilon(x)\to\delta(x)\).
Let us now calculate the integral
\begin{equation}\label{eq:line:box:integral}
  \begin{aligned}
    \int\limits_\nu^{\bar\nu}\! \chi_{l,\varepsilon}(\hat\nu) \frac{d\hat\nu}{\hat\nu^2}
    &= \\
    = \int\limits_\nu^{\nu_l+\varepsilon}\!\! \frac{\kappa_l}{2\varepsilon} \frac{d\hat\nu}{\hat\nu^2}
    &= \frac{\kappa_l}{2\varepsilon} \left( \frac{1}{\nu} - \frac{1}{\nu_l+\varepsilon} \right),
  \end{aligned}
\end{equation}
where we assumed \(\nu\) and \(\bar\nu\) to lie inside and outside the rectangular profile, respectively.
It is implied that \(\bar\nu\) does not intersect the profile of the next line.

It is convenient to introduce a coordinate \(u=(\nu-\nu_l)/\varepsilon\in[-1,1]\)
and to calculate the integral
\[
  \begin{aligned}
    \mathcal{P}_{\varepsilon}(\nu,\bar{\nu})
    &=
    \exp\Bigl[-ct\nu\!\!\int\limits_{\nu}^{\bar{\nu}}\!\chi_{l,\varepsilon}\bigl(\hat{\nu}\bigr)~\frac{d\hat{\nu}}{\hat{\nu}^{2}}\Bigr] = \\
    &= \exp\Bigl[-\frac{ct\kappa_l}{2(\nu_l+\varepsilon)}(1-u)\Bigr].
  \end{aligned}
\]
Thus, for \(\nu\) inside the line profile and \(\bar\nu > \nu_l+\varepsilon\),
we can write (see (\ref{tau}) and (\ref{eq:chi_SB:right_left})):
\begin{equation}\label{eq:P:epsilon}
  \begin{gathered}
    \mathcal{P}_\varepsilon(\nu,\bar\nu) = \\
    = \exp\!\Big[{-}\tau_l\frac{1-u}{2}\Big]\cdot\mathcal{P}(\nu_l^{+},\bar\nu)
    + \mathcal{O}(\varepsilon),
  \end{gathered}
\end{equation}
where \(\mathcal{P}(\nu_l^{+},\bar\nu)\) is the value of \(\mathcal{P}\) for the true delta function
at \(\nu\) slightly higher than \(\nu_l\).
This value does not depend on the details of the profile
(recall that the profiles of the adjacent lines are assumed to be nonoverlapping ones).

Let us now find the behavior of \(\chi_{\mathrm{SB},\varepsilon}^{-1}(\nu)\) inside the profile.
Let us write out
\[
  \chi_{\mathrm{SB},\varepsilon}^{-1}(\nu)
  =
  ct\nu\!\!\int\limits_\nu^\infty\! \mathcal{P}_\varepsilon(\nu,\bar\nu)\frac{d\bar\nu}{\bar\nu^2}.
\]
We will divide the integral into two parts from \(\nu\) to \(\nu_l + \varepsilon\)
and from \(\nu_l + \varepsilon\) to \(\infty\).
The first part when \(\varepsilon \rightarrow 0\) gives a negligible contribution of order \(\mathcal{O}(\varepsilon)\)
and, therefore, it does not affect the final result in the limit.
Let us substitute (\ref{eq:P:epsilon}) into the integral with the second part:
\begin{equation}
  \begin{aligned}
    \chi_{\mathrm{SB},\varepsilon}^{-1}(\nu)
    =
    \exp\!\Big[{-}\tau_l\frac{1-u}{2}\Big]\times \\
    \times ct\nu\!\!\int\limits_{\nu_l^{+}}^\infty\! \mathcal{P}(\nu_l^{+},\bar\nu) \frac{d\bar\nu}{\bar\nu^2}
    + \mathcal{O}(\varepsilon).
  \end{aligned}
\end{equation}
Finally, in the limit \(\varepsilon\to 0\), we obtain
\begin{equation}\label{eq:chi_SB:right:epsilon}
  \chi_{\mathrm{SB},\varepsilon}^{-1}(\nu)=\chi_{\mathrm{SB}}^{-1}(\nu_l^+)\; \exp\!\Big[{-}\tau_l\frac{1-u}{2}\Big].
\end{equation}

Let us now calculate the contribution from one line to the numerator:
\begin{equation}
  \mathcal{N}_{\varepsilon} = \!\int\limits_{\nu_l-\varepsilon}^{\nu_l+\varepsilon}\!\frac{\kappa_l \phi_\varepsilon(\nu-\nu_l)}{\chi_{\mathrm{SB},\varepsilon}(\nu)} R(\nu)\frac{d\nu}{\nu}.
\end{equation}
Taking all of the smoothly changing quantities outside the integral and passing to the variable \(u\), we obtain
\begin{equation}
  \begin{aligned}
    \mathcal{N}_{\varepsilon} &= \frac{\kappa_l R(\nu_l)}{2\nu_l\chi_{\mathrm{SB}}(\nu_l^+)} \int\limits_{-1}^{1} \exp\!\Big[{-}\tau_l\frac{1-u}{2}\Big]du = \\
    &= \frac{R(\nu_l)}{ct \chi_{\mathrm{SB}}(\nu_l^+)} \big(1 - e^{-\tau_l}\big).
  \end{aligned}
\end{equation}
This coincides exactly with (\ref{vklad}).
Summing this expression for all of the lines that fell into the range \((\nu_1\div\nu_2)\)
and integrating separately the contribution of the continuum from (\ref{eq:chi}),
we obtain the same mean as (\ref{chi_average_2}).

\section{Division into Interline Intervals}

Equation~(\ref{chi_average_D}) for the denominator and the contribution of the continuum
in Eq.~(\ref{chi_average_2}) for the numerator contain integrals of the form
\begin{equation}\label{F_int}
  \int\limits_{\nu_1}^{\nu_2}\!\!\frac{F(\nu)}{ct\WI{\chi}{SB}(\nu)}\frac{\mathrm{d}\nu}{\nu},
\end{equation}
where \(F(\nu)=R(\nu)\) for \(\mathcal{D}\) and \(F(\nu)=s(\nu)R(\nu)\) for \(\mathcal{N}\).
Since \(\WI{\chi}{SB}(\nu)\) has discontinuities at the line frequencies (see Fig.~\ref{fig:chi_sb_inv}),
these integrals, similarly to the contribution of the lines to the numerator~(\ref{chi_average_2}),
can be represented as a sum over the interline intervals:
\begin{equation}\label{eq:chi:average:denominator:intervals}
  \begin{aligned}
    \mathcal{F}
    &\equiv
    \!\int\limits_{\nu_1}^{\nu_2}\!\!
    \frac{F(\nu)}{ct\WI{\chi}{SB}(\nu)}\frac{d\nu}{\nu}
    =
    \sum_l \mathcal{F}_l, \\
    \mathcal{F}_l &\equiv\!
    \int\limits_{\nu_{l-1}}^{\nu_l}\!\!
    \frac{F(\nu)}{ct\WI{\chi}{SB}(\nu)}\frac{d\nu}{\nu}.
  \end{aligned}
\end{equation}
This division is unnecessary, but it can be convenient, in particular,
in the numerical realization of the derived formulas.
For the first and last intervals in (\ref{eq:chi:average:denominator:intervals}),
if necessary, only the parts that fell into the range \([\nu_1,\nu_2]\) should be taken.

Let us determine \(\delta\nu_l\equiv\nu_l-\nu_{l-1}\).
Consider the increment of the continuum between adjacent lines \(s_{l}\delta\nu_l/\nu_l\).
If it is great, then the radiation is absorbed by the continuum before the next line is reached,
the exponential contributions of the far lines are suppressed, and the expansion effect disappears.
However, in the interesting practical case, this increment remains small even at
\(s_l\lesssim10^3\) and \(\delta\nu_l/\nu_l\sim10^{-6}\) \citep{thesisBlinnikov2000,PotashovEtAl2021}.
Therefore, we will assume below that
\begin{equation}\label{eq:interval:small:condition}
  s_l\frac{\delta\nu_l}{\nu_l}\ll 1.
\end{equation}

For \(\nu_{l-1}<\nu<\nu_l\), the first term in Eq.~(\ref{chi_SB_sum}) for \(\WI{\chi}{SB}\)
can then be expanded in this small parameter:
\begin{equation}
  \frac{1{-}e^{s_l(\frac{\nu}{\nu_l}{-}1)}}{s_l}\approx 1-\frac{\nu}{\nu_l}.
\end{equation}
The contribution from it to \(\mathcal{F}_l\) will be
\begin{equation}\label{delta_F_1}
  \triangle\mathcal{F}_l\approx \frac{F(\nu_l)}{2}\left(\frac{\delta\nu_l}{\nu_l}\right)^2,
\end{equation}
where we took the integral~(\ref{eq:chi:average:denominator:intervals}) by neglecting the change of \(F(\nu)\)
in the interval \(\nu_{l-1}<\nu<\nu_l\).

Let us now turn to the second part of Eq.~(\ref{chi_SB_sum}).
Under the condition~(\ref{eq:interval:small:condition}), it is reduced to
\begin{equation}
  \nu\sum\limits_{m=l}^\infty\Big(\frac{1}{\nu_m}{-}\frac{1}{\nu_{m+1}}\Big)\exp\Big[{-}\nu (P_{l}^m{+}Q_l^m)\Big].
\end{equation}
Integrating this expression within the limits \(\nu_{l-1}<\nu<\nu_l\) with the weight \(d\nu/\nu\), we obtain
\begin{align}\label{second_part_after_int}
  &\delta\nu_l\sum\limits_{m=l}^\infty\Big(\frac{1}{\nu_m}{-}\frac{1}{\nu_{m+1}}\Big)\times \nonumber\\
  &\mspace{-10mu}\times\exp\Big[{-}\nu_l (P_{l}^m{+}Q_l^m)\Big]\cdot g\Big(\delta\nu_l (P_{l}^m{+}Q_l^m)\Big),
\end{align}
where the function \(g(x)\equiv (e^x-1)/x\).
Let us consider (\ref{second_part_after_int}) carefully.
At low values of the argument \(g(x)\approx 1\), while at high \(x\) the value of \(g(x)\)
will definitely be nulled by the exponential factor \(\exp[-x\nu_l/\delta\nu_l]\) in front of it.
Thus, we can set \(g(x)=1\) everywhere with a good accuracy.
Comparing the derived expression with Eq.~(\ref{chi_SB_plus}) for \(\WI{\chi}{SB}(\nu_l^+)\)
in the approximation~(\ref{eq:interval:small:condition}) and taking into account (\ref{delta_F_1}),
we will write the final result as
\begin{equation}\label{eq:chi:average:denominator:interval:sum}
  \mathcal{F}
  \simeq
  \sum_l F(\nu_l)
  \left[
    \frac{\delta\nu_l}{2\nu_l}
    +
    \frac{e^{-\tau_l}}
    {ct\WI{\chi}{SB}(\nu_l^+)}
  \right]\frac{\delta\nu_l}{\nu_l}.
\end{equation}
Note that the first term in square brackets above cannot be discarded.
It describes the contribution of the free propagation of radiation in the interline interval
before its encounter with the nearest line.
If the list consists of optically thick lines, then for \(\tau_l\gg1\)
the second term is exponentially suppressed by the factor \(e^{-\tau_l}\).
Without the first term in the limit of strong lines, \(\mathcal{F}\) would erroneously approach zero.

If the condition~(\ref{eq:interval:small:condition}) is fulfilled, then we can approximately calculate
the contribution of the continuum to the numerator \(\mathcal{N}\)~(\ref{chi_average_2})
as the sum~(\ref{eq:chi:average:denominator:interval:sum}), assuming \(F(\nu)=s(\nu)R(\nu)\),
and the denominator \(\mathcal{D}\)~(\ref{chi_average_D}) as the sum~(\ref{eq:chi:average:denominator:interval:sum})
with \(F(\nu)=R(\nu)\).
It should be emphasized once again that the expression of the integrals~(\ref{F_int})
via the sum~(\ref{eq:chi:average:denominator:interval:sum}) is an approximation.
In contrast, the sum in the numerator~(\ref{chi_average_2}) is an \emph{exact} expression
within the assumptions made.

\begin{figure*}[!t]
  \centering
  \includegraphics[width=0.9\textwidth]{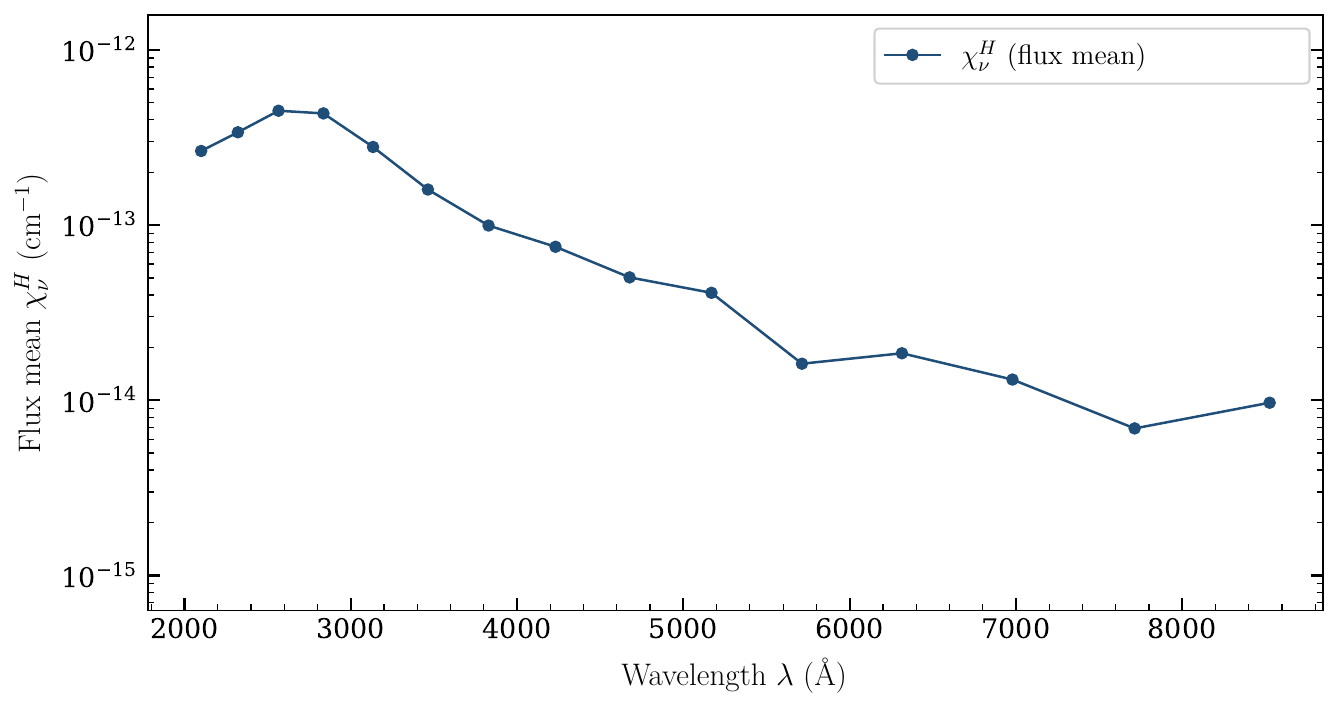}
  \caption{The group flux opacity \(\chi^H_\nu\) for the illustrative calculation described in the text.
    The points correspond to the centers of the frequency groups.}
  \label{fig:chi_avg}
\end{figure*}

Equation~(\ref{eq:chi:H:final}) in Fig.~\ref{fig:chi_avg} is illustrated for the same atomic data
and type~IIP SN envelope parameters as those in Fig.~\ref{fig:chi}.
The averaging was performed over a logarithmic frequency scale according to the operator~(\ref{average_new})
at \(\triangle^-=0.95\) and \(\triangle^+=1.05\), so that the width of each group is \(\triangle\ln\nu\approx0.10\).
The result illustrates a drop in opacity from the ultraviolet range with a high density of metal lines
to the optical and near-infrared ranges.

\section{Conclusions}

We constructed a deterministic multigroup averaging of the radiative transfer equations
for homologously expanding SN envelopes.
We introduced an operator with a measure \(d\nu/\nu=d\ln\nu\) for which the Doppler derivative
is averaged exactly and the group equations retain the form of the monochromatic ones.

In the diffusion and Sobolev approximations, the group flux opacity \(\chi^H_\nu\)
is expressed via the monochromatic expansion opacity \(\WI{\chi}{SB}\) obtained by \citet{Blinnikov1996}.
The quantity \(\WI{\chi}{SB}^{-1}\) has the meaning of the photon mean free path
along the accessible segment of the characteristic until the first interaction or the end of this segment.
The positions and strengths of all lines are taken into account in \(\WI{\chi}{SB}\)
before the transition to the group quantities.

The numerator of the flux mean is written as an exact (within the adopted assumptions)
sum of the continuum and discrete line contributions.
This result was confirmed by an independent derivation with line profile regularization.
For the denominator and the continuum part of the numerator, we obtained an approximate representation
in the form of a sum over interline intervals that is valid at a small continuum optical depth
between adjacent lines.

Thus, the derived formulas allow the group opacities to be calculated directly from a complete list of lines
without any preliminary opacity sampling (OS) or the substitution of the spectrum
by the opacity distribution (generalized ODF).
Our approach is applicable both to type~Ia SNe and to type~II SN envelopes
in the state of steady-state homologous expansion.

In the next paper, we are going to compare the group flux opacity derived here
with the approaches of \citet{FriendCastor1983} and \citet{EastmanPinto1993}.
The effective group opacity is directly constructed in these approaches and, therefore,
\(\chi^H_\nu\) rather than the intermediate monochromatic quantity \(\WI{\chi}{SB}\) should be compared with it.
The comparison of the Friend--Castor and Eastman--Pinto formulas directly with \(\WI{\chi}{SB}\)
made by \citet{conferencePaperBlinnikov1997,thesisBlinnikov2000} compares different frequency averaging levels
and, therefore, requires a revision.

\section*{FUNDING}
The work of M.Sh.~Potashov was performed within the State assignment
of the Keldysh Institute of Applied Mathematics of the Russian Academy of Sciences.
The work of A.V.~Yudin was performed within the State assignment
of the National Research Center ``Kurchatov Institute.''

\section*{CONFLICT OF INTEREST}
The authors of this work declare that they have no conflicts of interest.

\label{lastpage}

\printbibliography

\end{document}